\documentclass[aps,prd,superscriptaddress,preprintnumbers,10pt]{revtex4-2}
\usepackage{amsmath,amssymb,graphicx}
\usepackage[hidelinks]{hyperref}
\makeatletter
\AddToHook{env/figure/begin}{\ifdefined\Gread@transgroupfalse
  \let\Gread@transgrouptrue\Gread@transgroupfalse\fi}
\makeatother
\hypersetup{
  pdftitle={Neutral pion mass and sigma spectrum in a magnetic field with a dynamical quark anomalous magnetic moment},
  pdfauthor={Zhaolu Ouyang, Zigeng Ding, Xinyang Wang}}

\newcommand{\GeV}{\mathrm{GeV}}
\newcommand{\MeV}{\mathrm{MeV}}
\newcommand{\ii}{\mathrm{i}}
\newcommand{\Ree}{\operatorname{Re}}
\newcommand{\Imm}{\operatorname{Im}}

\begin{document}
\title{Neutral pion mass and sigma spectrum in a magnetic field with a dynamical quark anomalous magnetic moment}
\date{7 December, 2026}
\newcommand{\aust}{Center for Fundamental Physics, School of Mechanics and Physics,
  Anhui University of Science and Technology, Huainan, Anhui 232001, China}
\newcommand{\equalfirst}{Zhaolu Ouyang and Zigeng Ding contributed equally to this work and share first authorship.}
\author{Zhaolu Ouyang}
\thanks{\equalfirst}
\affiliation{\aust}
\author{Zigeng Ding}
\thanks{\equalfirst}
\affiliation{\aust}
\author{Xinyang Wang}
\email[Corresponding author: ]{wangxy@aust.edu.cn}
\affiliation{\aust}

\begin{abstract}
We study the neutral-pion pole mass, its temporal decay constant, and
the sigma spectrum in a magnetized two-flavor Nambu--Jona-Lasinio model
with a condensate-induced quark anomalous magnetic moment
$\kappa=v_2\sigma^2$. In the chiral
limit the bare pion vertex gives a negative curvature on the stationary
broken branch in the lowest Landau level for $0<v_2\sigma |q_fB|<1$.
Varying the Pauli interaction modifies the pion vertex and generates a
two-pion contact term, restoring the Goldstone pole. With higher Landau
levels included, our fitted parameters at $m_0=5\,\MeV$ and
$eB=0.20\,\GeV^2$ give $m_{\pi^0}^2=-0.01900\,\GeV^2$ with the bare kernel and
$+0.01548\,\GeV^2$ with the full kernel on the same quark background.
At $eB=0.41\,\GeV^2$ the pion is lighter and its
decay constant smaller than the central values from connected lattice
correlators. Varying the coefficient of the kinetic term considered here
cannot reproduce both values at fixed condensate. In the sigma channel
we find a vacuum quark-loop resonance. At the three nonzero fields studied
the lowest peak lies above the $d\bar d$ threshold, while a virtual pole lies below the
$u\bar u$ threshold on the sheet reached through both cuts.
\end{abstract}
\maketitle

\section{Introduction}

Although the neutral pion carries no electric charge, a magnetic field
changes its mass through the coupling to its quark constituents. At zero
temperature the mass extracted from the connected lattice correlator
decreases with increasing field \cite{Bali2018,Ding2021}. A continuum study
at physical quark masses finds the same decrease and an increasing temporal
decay constant \cite{DingZhang2026}. Its mass results are also summarized in
Ref.~\cite{DingZhangProceedings}. In the chiral
limit the neutral axial symmetry fixes the pion curvature at zero
frequency. At finite current quark mass, the pole position and the
coupling to the axial current also depend on the frequency dependence of
the pion propagator and the axial vertex.

At weak fields, chiral perturbation theory relates the pion mass and
decay constant to the magnetic response of the condensate
\cite{Shushpanov1997,Agasian2001,Adhikari2026}. In quark models a
decreasing pion mass has been obtained with a field-dependent coupling,
a nonlocal interaction, and meson fluctuations
\cite{Avancini2017,GomezDumm2020,Wen2023}. Previous studies have also
examined pion weak decay form factors \cite{Coppola2019} and mixing with
axial-vector mesons \cite{Coppola2024} in a magnetic field. The random phase approximation has
also been used to calculate the neutral pion and sigma masses from
quark loops in a Landau-level basis \cite{LiuWang2018}.

Previous Nambu--Jona-Lasinio (NJL) studies have examined the effect of
a prescribed quark anomalous magnetic moment (AMM) on thermodynamics
and meson poles \cite{Fayazbakhsh2014,Chaudhuri2019}. Thermodynamic
observables have been used to constrain the condensate dependence of the AMM
\cite{Kawaguchi2023}. In a nonlocal NJL model the quadratic dependence was
tested against lattice results for the average and difference of the light-quark
condensates \cite{Islam2023}. A functional renormalization group calculation
studied how the AMM arises from four-quark interactions \cite{Wen2026}.
For certain prescribed AMMs the neutral-pion
mass reaches zero at finite field and nonzero current quark mass
\cite{Xu2021,Aguirre2021,YangFeng2025}. A previous study with a
condensate-dependent AMM found a mass approaching zero from above
\cite{Lin2022}. An externally imposed Pauli coupling supplies an
additional source of axial symmetry breaking. When the condensate
itself generates the AMM, its pion variation must enter the response
to a neutral axial rotation.

In our previous work we determined the field-dependent NJL coupling
$G(B)$ and AMM coefficient $v_2(B)$ using the normalized pseudocritical
temperature and reference values of the squared constituent quark mass.
The magnetic response of the condensate at low and high temperatures
entered as a constraint \cite{mother}.
We also extended the Pauli interaction with $\kappa=v_2\sigma^2$ to
the neutral pion direction. The resulting pion vertex and two-pion
contact term enter the pole equation derived in Sec.~5 of
Ref.~\cite{mother}. With these parameters the neutral-pion mass
followed the decrease seen on the lattice without a fit to pion data.

In this work we ask why the squared pion mass can change sign when the
same quark propagator is used with different pion vertices. We first
determine the sign of the curvature in the lowest Landau level and then
calculate the pion pole mass and the temporal decay constant including
higher levels. In the scalar channel the magnetic field splits the
lowest quark-pair threshold into two flavor thresholds. We study how
this splitting appears in the sigma spectral function and in the poles
obtained by analytic continuation. We also examine how much the two
channels can change at fixed condensate when the meson action contains
a derivative interaction.

\section{Theoretical framework}
\label{sec:model}

We consider a uniform magnetic field along the $z$ direction in the
two-flavor NJL model at zero chemical potential \cite{NJL1961}.
We determine the constituent quark mass in the mean-field approximation
and calculate the meson propagators at zero spatial momentum in the random
phase approximation. We first work at zero temperature and return to
the thermal pion pole in Sec.~\ref{sec:thermal}. On the broken branch
the scalar field $\sigma>0$ gives $M=m_0+\sigma$ and
$\kappa_f=v_2(eB)\sigma^2$. We use $N_c=3$, $m_0=5\,\MeV$ and
$\Lambda=0.63704\,\GeV$, and linearly interpolate the mean values of
$G$ and $v_2$ in Table~3 of Ref.~\cite{mother}.

\subsection{Quark gap equation}
\label{sec:explicit-gap}
Let $b_f=|q_fB|$, $q_u=2e/3$, $q_d=-e/3$, and $p=|p_z|$. In Landau
level $n$ the quark energies and their dependence on $\sigma$ are specified by
\begin{align}
 r_{fn}&=\sqrt{M^2+2nb_f}, & a_f&=v_2\sigma^2b_f,
 & h_f&=v_2\sigma b_f,\\
 A_{fns}&=r_{fn}-s a_f, & E_{fns}&=\sqrt{p^2+A_{fns}^2},
 & d_{fns}&=\frac{M}{r_{fn}}-2s h_f.
 \label{eq:landau-definitions}
\end{align}
Here $d_{fns}=\partial_\sigma A_{fns}$ at fixed $G$ and $v_2$.
Our spin convention gives $\mathcal T_0=\{+1\}$ in the lowest Landau
level (LLL) and $\mathcal T_{n\geq1}=\{+1,-1\}$ for both flavors.
Sums over $f$, $n$, and $s$ below run over $u,d$, $n=0,1,\ldots$, and
$s\in\mathcal T_n$, respectively. We use the regulated measure
\begin{align}
 \mathcal I_{fn}[g]&=\frac{N_c b_f}{2\pi^2}\int_0^\infty dp\,R_N(p,n)g(p),
 \label{eq:landau-measure}\\
 R_N(p,n)&=\left[1+
 \left(\frac{p^2+2nb_f}{\Lambda^2}\right)^N\right]^{-1}.
 \label{eq:regulator}
\end{align}
One factor of $R_N$ multiplies each complete quark loop. We use $N=5$
for the central results. Magnetic-field-independent
regularization separates the vacuum and magnetic contributions before
regularizing \cite{Avancini2017,Avancini2019}.

With $\Omega=\sigma^2/(4G)+\Omega_q$ and
$\Omega_q=-\sum_{f,n}\mathcal I_{fn}[\sum_s E_{fns}]$, the stationarity
condition is
\begin{equation}
 0=\frac{d\Omega}{d\sigma}=\frac{\sigma}{2G}
 -\sum_{f,n}\mathcal I_{fn}\!
 \left[\sum_{s\in\mathcal T_n}\frac{A_{fns}}{E_{fns}}
 \left(\frac{M}{r_{fn}}-2s v_2\sigma b_f\right)\right].
 \label{eq:gap-landau}
\end{equation}
The second term in parentheses comes from varying the Pauli coupling
\cite{Lin2022}. Defining the condensate by the current-mass derivative
$C_f=(\partial\Omega_q/\partial m_f)_{\sigma,\kappa}$ gives
$Q=-(C_u+C_d)=\sigma/(2G)+2v_2\sigma J_2$, with
$J_2=\sum_f\partial\Omega_q/\partial\kappa_f$. We take the lowest
potential among the locally stable positive solutions. The explicit scalar
curvature and the vacuum limit are given in Appendix~\ref{app:kernels}.

\section{Neutral pion mass and axial current}
\label{sec:pion}
\subsection{Neutral axial symmetry and the pion pole}
\label{sec:axial-obstruction}
\label{sec:explicit-pion}
In our previous study we extended the background interaction to a
neutral pion field $\pi=\pi^0$ using $\rho=(\sigma^2+\pi^2)^{1/2}$
and $\Phi_5=\sigma+\gamma_5\tau_3\pi\,\ii$ \cite{mother}. The resulting
neutral Lagrangian is
\begin{equation}
 \mathcal L=\bar q\gamma^\mu(D_\mu q)\,\ii
              -\bar q\big[m_0+\Phi_5-v_2\rho\mathcal A_B\Phi_5\big]q
              -\frac{\rho^2}{4G}.
 \label{eq:neutral-completed-lagrangian}
\end{equation}
Here $D_\mu$ is the electromagnetic covariant derivative,
$\mathcal A_B=\operatorname{diag}(q_uB,q_dB)\Sigma_3$ and
$\Sigma_3=\gamma^1\gamma^2\,\ii$. The neutral axial rotation
$\delta\sigma=\alpha\pi$, $\delta\pi=-\alpha\sigma$ leaves $\rho$
invariant. The scalar tensor bilinear $\bar q\mathcal A_Bq$ and its
pseudoscalar partner $\bar q\gamma_5\tau_3\mathcal A_B q\,\ii$ rotate
with one another. Their combination in $\bar q\rho\mathcal A_B\Phi_5q$
is invariant. Retaining only $v_2\sigma^2\bar q\mathcal A_Bq$ instead
leaves an axial variation proportional to the pseudoscalar partner on
the background. For an externally prescribed Pauli coupling this variation enters the
axial Ward identity as an explicit breaking term.

For a purely magnetic field the electromagnetic axial anomaly vanishes.
At $m_0=0$ the homogeneous potential of the invariant action therefore
depends only on $\rho$. Its pion curvature obeys
\begin{equation}
 \left.F_\pi(0)\right|_{m_0=0}
 =\left.\frac{1}{\sigma}\frac{\partial\Omega}{\partial\sigma}
   \right|_{m_0=0}=0
 \quad\text{on a stationary broken branch}.
 \label{eq:static-goldstone-identity}
\end{equation}
This relates the gap equation to the neutral bound-state kernel
\cite{Munczek1995}. Expanding
$\rho\Phi_5=\sigma^2+\sigma\gamma_5\tau_3\pi\,\ii+\pi^2/2+O(\pi^3)$
at fixed $\sigma>0$ gives the Hamiltonian vertices of our previous study
\cite{mother},
\begin{equation}
 V_\pi=\beta\gamma_5\tau_3(1-v_2\sigma\mathcal A_B)\,\ii,\qquad
 W_{\pi\pi}=-v_2\beta\mathcal A_B,
 \label{eq:pionvertices}
\end{equation}
where $\beta=\gamma^0$, $V_\pi=\partial_\pi H$, and
$W_{\pi\pi}=\partial_\pi^2 H$ at $\pi=0$.

Writing $z=q_0^2$, the inverse propagator at rest is
\begin{align}
 \Pi_{VV}(z)&=\sum_w\sum_{a<0,b>0}
   \frac{2\Delta_{ab}|(V_\pi)_{ab}|^2}{\Delta_{ab}^2-z},\\
 F_\pi(z)&=\frac{1}{2G}+\mathcal S_{\pi\pi}-\Pi_{VV}(z),
 \qquad
 \mathcal S_{\pi\pi}=\sum_w\sum_{a<0}(W_{\pi\pi})_{aa}.
 \label{eq:pionkernel}
\end{align}
Here $a,b$ are negative- and positive-energy states,
$\Delta_{ab}=\epsilon_b-\epsilon_a$, and $\sum_w$ denotes the sum over
flavor, Landau levels and the measure in Eq.~\eqref{eq:landau-measure}.
The second derivative of the Hamiltonian gives the contact contribution
$\mathcal S_{\pi\pi}$. The spin sums in the bubble are given in
Appendix~\ref{app:kernels}.
The contact integrand and the pole equation are
\begin{equation}
 \mathcal C_{\pi,fn}=v_2 b_f\sum_{s\in\mathcal T_n}s\,\frac{A_{fns}}{E_{fns}},
 \label{eq:pion-explicit-contact}
\end{equation}
\begin{equation}
 F_\pi(m_{\pi^0}^2)=\frac{1}{2G(eB)}
  +\sum_{f=u,d}\sum_{n=0}^\infty\mathcal I_{fn}
    [\mathcal C_{\pi,fn}-\mathcal B_{\pi,fn}(m_{\pi^0}^2)]=0.
 \label{eq:pion-explicit-pole}
\end{equation}
For an isolated pion below the pair threshold, the pole normalization is
$S_\pi=-F_\pi'(m_\pi^2)>0$.

\subsection{Sign of the pion curvature}
\label{sec:bare-completion-diagnostic}
To isolate the effect of the pion couplings, we keep the stationary quark
background and use the bare pion vertex $P=\beta\gamma_5\tau_3\,\ii$
with no pion contact interaction. Since $\{H,P\}=0$ and $P^2=1$,
the bubble connects each state to its negative-energy partner with
unit strength. The corresponding inverse propagator is
\begin{equation}
 F_{\pi,\mathrm{bare}}(z)=\frac{1}{2G}
 -\sum_{f,n}\mathcal I_{fn}
 \left[\sum_{s\in\mathcal T_n}\frac{4E_{fns}}{4E_{fns}^2-z}\right].
 \label{eq:bare-control-kernel}
\end{equation}
Consider first $m_0=0$ and use the LLL in both the gap and pion equations.
On a stationary broken solution with $G>0$ and $0<h_f=v_2\sigma b_f<1$
for each flavor, $A_{f0}=\sigma(1-h_f)>0$. Eliminating $1/(2G)$ by the
gap equation yields
\begin{align}
 F_{\pi,\mathrm{bare}}^{\rm LLL}(0)
 &=\sum_f\mathcal I_{f0}
   \left[\frac{(1-h_f)(1-2h_f)-1}{E_{f0}}\right]
 =\sum_f\mathcal I_{f0}
   \left[\frac{-3h_f+2h_f^2}{E_{f0}}\right]<0,\\
 F_{\pi,\mathrm{full}}^{\rm LLL}(0)
 &=\sum_f\mathcal I_{f0}
   \left[\frac{(1-h_f)(1-2h_f)+h_f(1-h_f)-(1-h_f)^2}
   {E_{f0}}\right]=0.
 \label{eq:lll-chiral-obstruction}
\end{align}
For $0<h_f<1$, each flavor contributes a negative curvature to the bare
kernel. In the full kernel the change in the pion vertex and the
two-pion contact cancel the residual curvature on the stationary
branch. The neutral pion is then massless, as required by the axial
symmetry.

\begin{figure}[htbp]
\centering
\includegraphics[width=.64\linewidth]{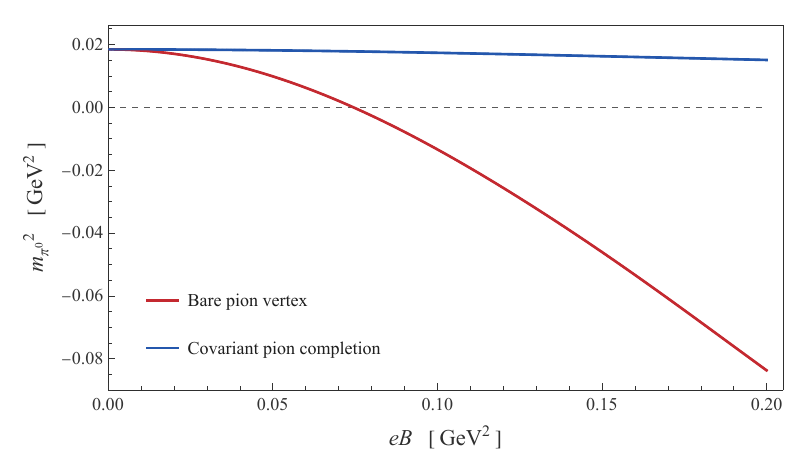}
\caption{Squared pion pole mass with the bare and completed kernels on the same scalar background. Both curves use the reference parameters of Ref.~\cite{Lin2022} and the loop regulator of the present work. The dashed line marks $m_{\pi^0}^2=0$.}\label{fig:bare-completion}
\end{figure}

Figure~\ref{fig:bare-completion} shows what happens at finite current
quark mass when higher Landau levels are included. For this figure we
take $m_0=5\,\MeV$, $\Lambda=0.62418\,\GeV$, $G\Lambda^2=2.014$ and
$v_2=2.30\,\GeV^{-3}$ from a previous study \cite{Lin2022}. The
polarization function in Eqs.~(38)--(40) of that study contains bare
pseudoscalar vertices, and the reported pion mass approaches zero from above.
In our calculation both curves use the same solution of
Eq.~\eqref{eq:gap-landau} and the same loop regulator. At
$eB=0.10\,\GeV^2$ we obtain $m_{\pi^0}^2=-0.01342$ and
$+0.01731\,\GeV^2$ for the bare and full kernels, respectively. Since
$F_{\pi,\mathrm{bare}}'(z)<0$ below the first pair threshold, the
negative squared pole implies a negative curvature at $z=0$. The
scalar solution is locally unstable in the pion direction for this
prescription. Identifying the equilibrium phase would require comparing
free energies for backgrounds with and without a pion condensate.

With our fitted parameters both squared poles are positive at
$eB=0.10\,\GeV^2$. The bare squared pole crosses zero at
$eB\simeq0.129\,\GeV^2$. At
$eB=0.20\,\GeV^2$ the two squared poles are $-0.01900$ and
$+0.01548\,\GeV^2$ on the same background. The latter gives
$m_{\pi^0}=124.42\,\MeV$, close to the connected lattice value of
$124.7\pm2.7\,\MeV$ \cite{DingZhang2026}. Both kernels use the same
AMM in the quark propagator. We examine the effect of switching
off the AMM itself in Sec.~\ref{sec:controls}.

\subsection{Temporal axial current}
\label{sec:axial}
In a magnetic field the temporal and spatial components of the pion
axial matrix element can differ \cite{Fayazbakhsh2013,Coppola2019}.
A previous study calculated the axial matrix element with a bare pion
vertex and used $-\sigma/(2G)$ for the condensate in its
Gell-Mann--Oakes--Renner (GMOR) analysis \cite{Lin2022}. Here we use
the pion vertex obtained from the Pauli interaction and the condensate
defined by the current-mass derivative in Sec.~\ref{sec:explicit-gap}.
For a pion at rest we couple a spatially uniform temporal source to
$J_{A,3}^0=q^\dagger Q_A q$, with $Q_A=\gamma_5\tau_3/2$.
The spatial regulator commutes with this rotation, and the Hamiltonian
obeys
\begin{equation}
 [H,Q_A]\,\ii=\sigma V_\pi+m_0P.
 \label{eq:commutator}
\end{equation}
For a bare pion insertion on the same background the residual is
\begin{equation}
 [H,Q_A]\,\ii-\sigma P-m_0P=-\kappa P\mathcal A_B.
 \label{eq:bare-ward-residual}
\end{equation}
We evaluate the axial and pseudoscalar insertions independently in the
quark loop,
\begin{align}
 L(z)&=\sum_w\sum_{a<0,b>0}
   \frac{2\Imm[(Q_A)_{ab}(V_\pi)_{ab}^{*}]}{\Delta_{ab}^2-z},\\
 \Pi_{PV}(z)&=\sum_w\sum_{a<0,b>0}
   \frac{2\Delta_{ab}\Ree[P_{ab}(V_\pi)_{ab}^{*}]}{\Delta_{ab}^2-z}.
 \label{eq:mixed}
\end{align}
For a pion at rest these matrix elements give
\begin{equation}
 \langle0|J_{A,3}^0|\pi^0(q)\rangle=q_0 f_\pi^t\,\ii,
 \qquad f_\pi^t=\frac{L(m_\pi^2)}{\sqrt{S_\pi}},
 \qquad \rho_\pi=\frac{\Pi_{PV}(m_\pi^2)}{\sqrt{S_\pi}}.
 \label{eq:fpi}
\end{equation}
The gap equation and the commutator then imply an off-shell Ward identity,
\begin{equation}
 zL(z)-m_0\Pi_{PV}(z)+\sigma F_\pi(z)=0.
 \label{eq:ward}
\end{equation}
At the pole it gives the partially conserved axial current (PCAC) relation
$m_\pi^2 f_\pi^t=m_0\rho_\pi$. The factor $m_0$ follows from using
$\tau_3/2$ in the axial current and $\tau_3$ in the pseudoscalar density.

\begin{figure}[htbp]
\centering
\includegraphics[width=.64\linewidth]{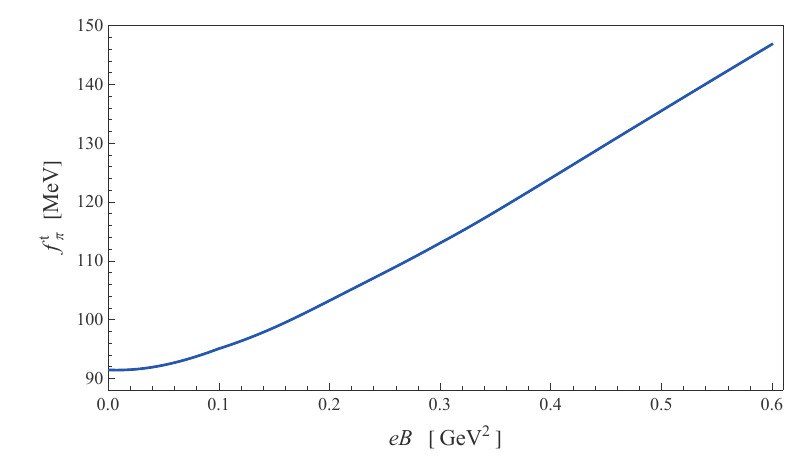}
\caption{Temporal decay constant of the neutral pion from the axial-current matrix element at zero spatial momentum. The curve uses the mean field-dependent $G$ and $v_2$.}\label{fig:axial}
\end{figure}

In Fig.~\ref{fig:axial} we show the temporal decay constant obtained
from this matrix element. The overall increase can be seen by comparing its vacuum value of
$91.42\,\MeV$ with $146.80\,\MeV$ at $eB=0.60\,\GeV^2$.
At the eight reference fields the ratio
$R_{\rm GMOR}=(m_\pi f_\pi^t)^2/(m_0Q)$ stays within one percent
of unity. Thus the GMOR relation \cite{GMOR1968} remains a good
approximation at the current mass used here.

\subsection{A derivative interaction in the meson action}
\label{sec:derivative-sensitivity}
The gap equation constrains the interaction for homogeneous fields. To
study how the pion pole depends on the meson kinetic term, we introduce
the neutral doublet $\Phi=(\sigma,\pi^0)$ and consider
\begin{equation}
 \Delta\mathcal L=\frac{c_t(B)}{2}
 \big[D_0\Phi\cdot D_0\Phi-D_z\Phi\cdot D_z\Phi\big],
 \qquad c_t(0)=0 .
 \label{eq:derivative-deformation}
\end{equation}
Here $D_\mu\Phi$ includes the neutral axial source. The longitudinal
combination respects boosts along the magnetic field at zero temperature.
Only the temporal term contributes at zero spatial momentum. A
calculation at finite spatial momentum would also have to account for
the three-dimensional regulator. The interaction vanishes on the static
homogeneous background and preserves the vacuum calibration. At finite
frequency it gives
\begin{equation}
 F_\pi(z)\to F_\pi(z)-c_tz,\qquad
 L(z)\to L(z)+\sigma c_t,\qquad
 -F_\pi'(z)\to -F_\pi'(z)+c_t .
 \label{eq:derivative-response}
\end{equation}
The changes in the axial vertex and the inverse propagator cancel in
the Ward identity~\eqref{eq:ward}. At fixed background, differentiating
the pole equation gives $dz/dc_t=-z/S_{\pi,c}$, where
$S_{\pi,c}=-F_\pi'(z)+c_t$ at $z=m_{\pi^0}^2$. Increasing $c_t$
therefore lowers the pion mass as long as the pole remains isolated
with $z>0$ and positive residue. We test this dependence against the
lattice mass and decay constant in Sec.~\ref{sec:controls}.

An independent tensor condensate provides another mechanism for a quark
magnetic moment \cite{Ferrer2014}. In a previous NJL calculation the
pion mixed with an independent pseudotensor field through a coupled
propagator \cite{ChaoLiu2023}. Here the tensor and pseudotensor couplings
are fixed functions of $\sigma$ and $\pi$. Differentiating those functions
gives the pion vertex and the contact term in Eq.~\eqref{eq:pionvertices}.
Matching the background magnetic moment alone thus leaves the response
to pion fluctuations undetermined.

\section{Sigma spectrum in a magnetic field}
\label{sec:scalar}

\begin{figure}[htbp]
\centering
\includegraphics[width=.84\linewidth]{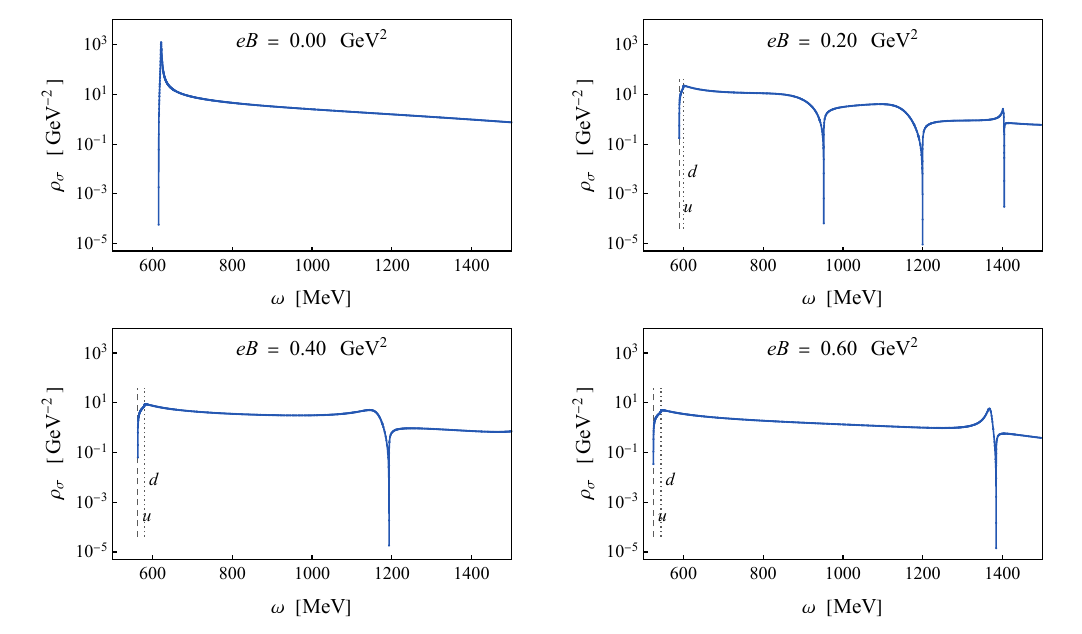}
\caption{Scalar spectral density at zero spatial momentum. Each curve contains 500 calculated points. The dashed and dotted lines mark the $u\bar u$ and $d\bar d$ lowest-Landau-level thresholds, respectively.}\label{fig:scalar}
\end{figure}

We now turn to the scalar channel. A fluctuation along the scalar
direction changes both the constituent mass and the quark AMM. Since
$\kappa=v_2\sigma^2$ on the background, its first and second
derivatives give the sigma vertices
\begin{equation}
 V_\sigma=\beta(1-2v_2\sigma\mathcal A_B),\qquad
 W_{\sigma\sigma}=-2v_2\beta\mathcal A_B=2W_{\pi\pi}.
 \label{eq:scalarvertices}
\end{equation}
The two-sigma contact is twice the two-pion contact. This factor follows
from the different second derivatives of the same Pauli interaction
along the radial and pion directions.

With $\mathcal B_{\sigma,fn}$ as given in Appendix~\ref{app:kernels},
the scalar pole equation at zero spatial momentum is
\begin{equation}
 F_\sigma(z_\sigma)=\frac{1}{2G(eB)}
 +\sum_{f,n}\mathcal I_{fn}
 \!\left[2\mathcal C_{\pi,fn}-\mathcal B_{\sigma,fn}(z_\sigma)\right]=0.
 \label{eq:sigma-explicit-pole}
\end{equation}
At zero frequency, $F_\sigma(0)=d^2\Omega/d\sigma^2$. A resonance has a complex energy
$\sqrt{z_\sigma}=m_{\sigma,\mathrm{pole}}-(\Gamma_\sigma/2)\,\ii$,
where $m_{\sigma,\mathrm{pole}}$ is the pole mass and $\Gamma_\sigma$
is the pole width.

Figure~\ref{fig:scalar} shows the spectral density at zero temperature,
\begin{equation}
 \rho_\sigma(\omega)=\frac{1}{\pi}
 \Imm\frac{1}{F_\sigma((\omega+0^+\,\ii)^2)}.
 \label{eq:retarded}
\end{equation}
In vacuum the peak at $621.4\,\MeV$ lies close to the pole on the second
sheet, $\omega_p=(621.312-0.902\,\ii)\,\MeV$. The corresponding pole width is
$1.80\,\MeV$ and comes from decay into a quark pair. A comparison with the
physical $f_0(500)$ requires the isoscalar $\pi\pi$ channel
\cite{Caprini2006}.

The magnetic field separates the $u\bar u$ and $d\bar d$ thresholds.
At $eB=0.40\,\GeV^2$ they lie at $563.02$ and $580.25\,\MeV$,
respectively. The lowest spectral peak occurs at $582.22\,\MeV$, just
above the opening of the $d\bar d$ channel. The two sides of this peak
have different shapes. The spectrum reaches half its maximum at
$568.63\,\MeV$ on the low-energy side and at $710.18\,\MeV$ on the
high-energy side. The interval crosses the $d\bar d$ threshold, so its
width of $141.55\,\MeV$ characterizes the line shape on the real axis.
At $eB=0.20$ and $0.60\,\GeV^2$ the lowest peak also lies just above
the $d\bar d$ threshold, by $1.9$ and $3.0\,\MeV$, respectively. Higher
Landau levels produce structure at larger energies, as also seen in a
previous quark--meson study \cite{LiWangSpectral}.

\begin{table}[tb]
\caption{Sigma spectral peaks and poles. All energies are in MeV. The spectral FWHM is the full width of the lowest peak at half maximum on the real axis. The vacuum pole is on the second sheet. At finite field the virtual poles are on the sheet reached through both lowest flavor cuts.}\label{tab:scalar}
\begin{ruledtabular}
\begin{tabular}{rrrrr}
$eB$ [$\GeV^2$] & First threshold & Lowest peak & Spectral FWHM & Pole energy \\
\hline
0.00 & 615.300 & 621.412 & 1.840 & $621.312-0.902\,\ii$ \\
0.20 & 589.331 & 601.841 & 215.976 & 585.296 (virtual) \\
0.40 & 563.019 & 582.219 & 141.554 & 558.845 (virtual) \\
0.60 & 524.620 & 546.675 & 153.798 & 519.311 (virtual) \\
\end{tabular}
\end{ruledtabular}
\end{table}

To locate the poles in Table~\ref{tab:scalar}, we continue the inverse
propagator through the quark-pair cuts. Crossing the lowest cut of flavor
$f$ reverses the sign of the longitudinal relative momentum
$p_f=\sqrt{\omega^2/4-A_{f0}^2}$. Both channels are open at the
finite-field peaks in Fig.~\ref{fig:scalar}. On the sheet reached
through both cuts we find a real pole below the first threshold at each
of the three fields. These are virtual states. For example, at
$eB=0.40\,\GeV^2$ the pole on this sheet lies at $558.845\,\MeV$.
Crossing only the $u\bar u$ cut gives a pole at $519.60\,\MeV$. We find
no bound-state pole on the physical sheet for the backgrounds in the
table. Following the poles as the thresholds separate would establish
whether one of these virtual states is continuously connected to the
vacuum resonance.

We can examine the sensitivity of the virtual pole without changing the
quark spectrum. Equation~\eqref{eq:derivative-deformation} adds $-c_tz$
to $F_\sigma(z)$. As an illustration we choose
$c_t(B)=0.0185612[eB/(0.41\,\GeV^2)]^2$, which gives
$c_t=0.1S_\pi$ at $eB=0.41\,\GeV^2$, with $S_\pi$ evaluated
in the original action.
At $eB=0.40\,\GeV^2$ the pole moves from $558.845$ to $562.609\,\MeV$
on the sheet reached through both cuts. The threshold stays at
$563.019\,\MeV$, reducing the separation from $4.17$ to $0.41\,\MeV$. The common shift of the two inverse propagators follows
from the particular kinetic term in Eq.~\eqref{eq:derivative-deformation}.
For example, the axial symmetry also allows a term proportional to
$\lambda(B)\,\partial_\parallel(\Phi^2)\cdot\partial_\parallel(\Phi^2)$,
where the derivatives are contracted in the $(t,z)$ plane. At quadratic
order about $(\sigma,0)$ it changes only the radial kinetic term.
Pion data alone therefore leave this part of the scalar response
undetermined.

\section{Numerical results and discussion}
\label{sec:results}

\subsection{Magnetic-field dependence of the pion mass and decay constant}
\label{sec:controls}

\begin{figure}[htbp]
\centering
\includegraphics[width=.64\linewidth]{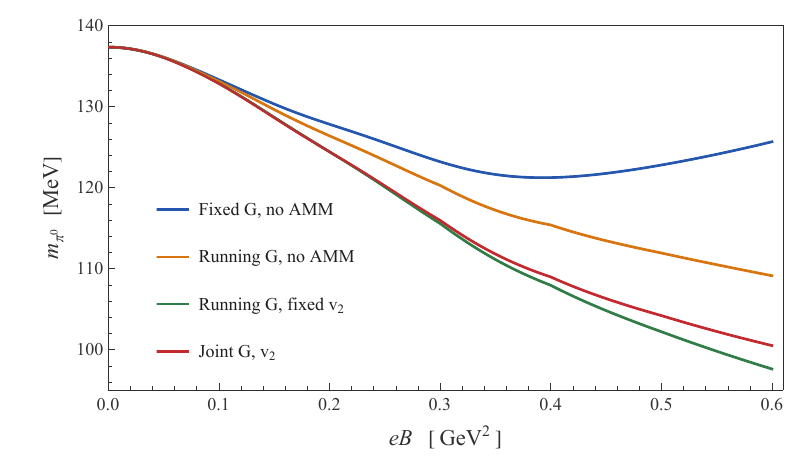}
\caption{Neutral-pion pole mass for four choices of $G$ and $v_2$ with a common vacuum calibration. The red curve uses the mean field-dependent parameters of Ref.~\cite{mother}.}\label{fig:mass}
\end{figure}

\begin{figure}[htbp]
\centering
\includegraphics[width=.64\linewidth]{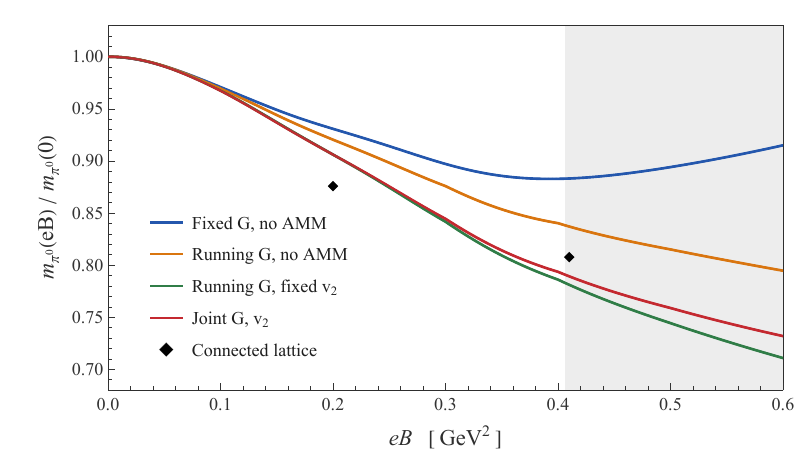}
\caption{Neutral-pion masses divided by their vacuum values. The curves use the four parameter choices of Fig.~\ref{fig:mass}. The two lattice points show the central values from connected correlators \cite{DingZhang2026}. The vacuum masses are $137.32\,\MeV$ in the model and $142.4\,\MeV$ on the lattice. The shaded region marks $eB>\Lambda^2$.}\label{fig:mass-normalized}
\end{figure}

In Fig.~\ref{fig:mass} we compare the neutral-pion pole masses for four
choices of $G$ and $v_2$, all with the same vacuum mass of
$137.32\,\MeV$. For fixed $G$ and vanishing AMM the mass first decreases
and then rises at larger fields. The upturn disappears when we use the
fitted $G(B)$. Turning on the quark AMM at the same $G(B)$ lowers the
mass further. To separate this effect from the field dependence of the
AMM coefficient, we also hold $v_2$ at its value at $eB=0.20\,\GeV^2$.
The two curves then coincide at that field, but the fixed $v_2$ gives
a larger mass reduction at stronger fields.
Figure~\ref{fig:mass-normalized} shows the masses divided by their
vacuum values. With both fitted interactions the ratio falls to
$0.732$ at $eB=0.60\,\GeV^2$.

We compare the mass and temporal decay constant at the two nonzero
fields common to our calculation and the continuum lattice results in
Tables~II--IV of Ref.~\cite{DingZhang2026}. The lattice study averages the connected
$u\bar u$ and $d\bar d$ pseudoscalar correlators and extracts the mass
and amplitude from their Euclidean time dependence. In our calculation
the two flavors contribute to a single inverse propagator. Its zero
fixes the pion mass, and its slope fixes the pole normalization in
Eq.~\eqref{eq:fpi}. The axial current has the same
$\tau_3/2$ normalization in both calculations. At finite field the two
flavor correlators differ. For example, at $eB=0.41\,\GeV^2$ the
separate connected lattice masses are $107.7\pm2.6$ and
$125.6\pm1.8\,\MeV$, whereas the mass extracted from the averaged
correlator is $115.0\pm2.1\,\MeV$. We use the latter as a
phenomenological comparison for the collective pion pole.

At $eB=0.20\,\GeV^2$ our fitted parameters give
$(m_{\pi^0},f_\pi^t)=(124.42,103.18)\,\MeV$, compared with
$(124.7\pm2.7,106.7\pm1.4)\,\MeV$ on the lattice. At
$eB=0.41\,\GeV^2$ we obtain $(108.37,125.15)\,\MeV$, compared with
$(115.0\pm2.1,131.8\pm1.4)\,\MeV$.

At $eB=0.20\,\GeV^2$ the mass
falls to $0.906$ of its vacuum value in the model and $0.876$ on the
lattice. At $eB=0.41\,\GeV^2$ the corresponding ratios are $0.789$
and $0.808$. The model thus gives a smaller fractional decrease at the
first field and a larger one at the second, where the decay-constant
ratios are $1.369$ in the model and $1.536$ on the lattice. Uncertainties on the
lattice ratios require correlations with the vacuum measurement.
At $eB=0.41\,\GeV^2$, switching off the
AMM and solving the gap equation again with the same $G(B)$ gives
$(114.93,124.18)\,\MeV$. This brings the mass closer to the lattice
central value and moves the decay constant slightly farther away.

Finally, we fix the quark background at $eB=0.41\,\GeV^2$ and determine
$c_t$ from each lattice observable in turn. Matching the mass of
$115.0\,\MeV$ gives $c_t=-0.02087$ and $f_\pi^t=117.80\,\MeV$.
Matching the decay constant of $131.8\,\MeV$ gives $c_t=+0.01994$ and
$m_{\pi^0}=102.96\,\MeV$ on the same positive-residue branch. The two
central values therefore require opposite signs of $c_t$.

\subsection{Sensitivity to model parameters and regularization}
\label{sec:regulator}

The shaded region in Fig.~\ref{fig:mass-normalized} starts at
$eB=\Lambda^2\simeq0.406\,\GeV^2$. To examine the regularization there,
we change the exponent of $R_N$ from $N=5$ to $4$ and $6$ and match the
constituent mass and source condensate of the reference calculation at
each field. At $eB=0.41\,\GeV^2$ the pion mass spans
$108.30$--$108.48\,\MeV$ and $f_\pi^t$ spans
$125.06$--$125.16\,\MeV$. Fixing the condensate already constrains the
product $m_\pi^2(f_\pi^t)^2$ through the approximate GMOR relation.
The scalar pole shows a larger sensitivity. At $eB=0.40\,\GeV^2$ the
virtual pole on the sheet reached across both lowest Landau-level cuts
moves from $525$ to $581\,\MeV$ as $N$ increases from 4 to 6. Its
distance below the first pair threshold decreases from $14.19$ to
$0.65\,\MeV$.

Repeated fits give a separate measure of the parameter sensitivity.
At $eB=0.41\,\GeV^2$, the published marginal fit dispersions
allow a standard deviation of $0.033$--$0.183\,\MeV$ for the pion mass
in linear response, depending on the unknown parameter correlations
\cite{mother}. This range describes the training spread for the chosen
action. The regulator dependence and the freedom in $c_t$ are additional
sources of model uncertainty.

\subsection{The pion pole at finite temperature}
\label{sec:thermal}

At finite temperature we keep $G(B)$ and $v_2(B)$ fixed at each field
and solve for $\sigma_T$ at zero chemical potential. Let
$t_{fns}=\tanh[E_{fns}/(2T)]$. With the spin sets $\mathcal T_n$ and
the measure $\mathcal I_{fn}$ of Sec.~\ref{sec:explicit-gap}, the gap
equation and the two-pion contact term become
\begin{align}
 \frac{\sigma_T}{2G(B)}
   &=\sum_{f,n}\mathcal I_{fn}\!\left[
      \sum_{s\in\mathcal T_n}t_{fns}\frac{A_{fns}d_{fns}}{E_{fns}}\right],
      \label{eq:thermal-gap-explicit}\\
 \mathcal S_{\pi\pi}(T)
   &=\sum_{f,n}\mathcal I_{fn}\!\left[
       v_2 b_f\sum_{s\in\mathcal T_n}s\,t_{fns}\frac{A_{fns}}{E_{fns}}\right].
      \label{eq:thermal-pion-contact-explicit}
\end{align}
We use one factor of $R_5$ in each quark loop, including both the vacuum
and the thermal contributions to the gap, pion and current equations.
This follows the prescription studied for the chiral condensate in
Ref.~\cite{XueYuWang2022}. At zero spatial momentum the pole satisfies
\begin{equation}
 \frac{1}{2G(B)}+\mathcal S_{\pi\pi}(T)-\Pi_{\pi^0}(m_{\pi^0}^2;T)=0.
 \label{eq:thermal-pion-pole-explicit}
\end{equation}
The bubble includes quark-pair creation with weight
$1-n_F(E_a)-n_F(E_b)$ and scattering between thermally occupied
branches, where $n_F$ is the Fermi distribution. The scalar spectra
in Sec.~\ref{sec:scalar} are at $T=0$.

At zero field the pion reaches the pair threshold at
$T_M=204.1\,\MeV$. The lowest Landau level changes the threshold
behavior at finite field~\cite{Mao2019,Avancini2019,ShengWang2021}, where the pion
spectrum can show several distinct structures~\cite{Mei2026}.
For example, at $eB=0.20\,\GeV^2$ and $T=250\,\MeV$, the pion pole
lies outside the scattering cut and $1.35\,\MeV$ below the pair
threshold. Its decay constant has fallen to $17.79\,\MeV$. The strength
of this pole in the temporal axial-current correlator, proportional to
$[m_{\pi^0}(T)f_\pi^t(T)]^2$ in the variable $\omega^2$, is only
$0.87\%$ of its zero-temperature value at the same field. An isolated
pole near threshold can therefore carry very little axial strength.
The role of the pion residue in defining the Mott crossover was
discussed in a previous study~\cite{AvanciniMott2026}. Spatial
screening masses instead measure the decay of static correlations and
have been used to study chiral and axial symmetry at finite
temperature~\cite{Sheng2022,DingScreen2025,ShengEtAl2026preprint}.

\section{Conclusions}
\label{sec:conclusion}

In this work we studied the neutral pion and sigma meson in a magnetic
field with a condensate-dependent quark AMM. We found that the sign of
the squared pion pole mass can depend on how the Pauli interaction enters
the pion channel even when the quark spectrum is held fixed. With a
bare pion vertex the curvature is negative on the stationary broken
branch in the chiral lowest-Landau-level limit for $0<v_2\sigma|q_fB|<1$.
The Pauli interaction modifies the pion vertex and generates a two-pion
contact term. Together they restore the Goldstone pole. The
comparison at finite quark mass shows that this distinction persists
with higher Landau levels included.

With the parameters fixed in our previous study, the pion becomes
lighter and its temporal decay constant increases relative to vacuum
at the two fields shared with the connected lattice calculation.
At $eB=0.41\,\GeV^2$ the mass decrease is stronger and the enhancement
of $f_\pi^t$ weaker than on the lattice. A derivative interaction
preserving the axial Ward identity illustrates how the two measurements
constrain the dynamics. At fixed condensate, increasing its coefficient
raises the decay constant over the range studied but lowers the pion
mass. Matching one lattice central value leaves a discrepancy in the
other.

In the scalar channel we obtained a vacuum quark-loop resonance at
$(621.3-0.90\,\ii)\,\MeV$. At $eB=0.20$, $0.40$ and $0.60\,\GeV^2$
the lowest spectral peak lies just above the opening of the $d\bar d$ channel. On the sheet
reached through both lowest cuts we find a virtual pole below the
$u\bar u$ threshold. At $eB=0.40\,\GeV^2$, adding the same derivative
interaction to the scalar kernel can move this pole from $4.17$ to
$0.41\,\MeV$ below threshold with no change in the quark energies.
It would be interesting to follow the pole as the two thresholds
separate and to include the $\pi\pi$ channel in a comparison with the
physical $f_0(500)$.

\begin{acknowledgments}
Z.O. acknowledges support from the Innovation and Entrepreneurship
Training Program for College Students (Grant No.~202510361124).
X.W. acknowledges support from the National Natural Science
Foundation of China (Grant Nos.~12675170 and 12635010) and Anhui
University of Science and Technology (Grant No.~YJ20240001).

\end{acknowledgments}

\appendix
\section{Explicit Landau-level kernels}
\label{app:kernels}

On the locally stable branch the scalar curvature is
\begin{equation}
 \Omega''(\sigma)=\frac{1}{2G}
 -\sum_{f,n}\mathcal I_{fn}\!\left[
  \sum_{s\in\mathcal T_n}\left\{
   \frac{p^2d_{fns}^2}{E_{fns}^3}
   +\frac{A_{fns}}{E_{fns}}
      \left(\frac{2nb_f}{r_{fn}^3}-2s v_2b_f\right)
  \right\}\right]>0.
 \label{eq:gap-curvature-explicit}
\end{equation}
At zero field the gap equation reduces to
\begin{equation}
 \frac{M-m_0}{2G(0)}
  -\frac{N_cN_f}{\pi^2}\int_0^\infty dp\,p^2R_N^{(0)}(p)
     \frac{M}{E_p}=0,
 \label{eq:gap-vacuum}
\end{equation}
where $N_f=2$, $E_p=\sqrt{p^2+M^2}$ and
$R_N^{(0)}(p)=[1+(p^2/\Lambda^2)^N]^{-1}$.

In the LLL let $A_{f0}=M-a_f$,
$E_{f0}=(p^2+A_{f0}^2)^{1/2}$, and $c_{f0}=1-h_f$. In higher levels put
\begin{equation}
 c_{fns}=1-s h_f M/r_{fn},\qquad \Delta_{fn}=E_{fn+}+E_{fn-},\qquad
 X_{fn}=\frac{nb_f}{r_{fn}^2}
 \left[1+\frac{p^2+a_f^2-r_{fn}^2}{E_{fn+}E_{fn-}}\right].
 \label{eq:pion-explicit-coefficients}
\end{equation}
The spin-preserving and spin-changing transitions give the bubble integrands
\begin{align}
 \mathcal B_{\pi,f0}(z)&=\frac{4E_{f0}c_{f0}^2}{4E_{f0}^2-z},\\
 \mathcal B_{\pi,fn}(z)&=
  \sum_{s=\pm1}\frac{4E_{fns}c_{fns}^2}{4E_{fns}^2-z}
  +\frac{4h_f^2X_{fn}\Delta_{fn}}{\Delta_{fn}^2-z},
  \qquad n\geq1.
 \label{eq:pion-explicit-bubbles}
\end{align}

In vacuum the pion pole equation~\eqref{eq:pion-explicit-pole} reads
\begin{equation}
 \frac{1}{2G(0)}
  -\frac{4N_cN_f}{\pi^2}\int_0^\infty dp\,p^2R_N^{(0)}(p)
     \frac{E_p}{4E_p^2-m_{\pi^0}^2}=0.
 \label{eq:pion-vacuum-pole}
\end{equation}

Using the notation of Eq.~\eqref{eq:landau-definitions}, the summed strength
of the two transitions between spin branches at $n\geq1$ is
\begin{equation}
 Y_{fn}=\frac{2nb_f}{r_{fn}^2}
 \left(1+\frac{p^2+A_{fn+}A_{fn-}}{E_{fn+}E_{fn-}}\right).
 \label{eq:sigma-cross-strength}
\end{equation}
With $d_{f0}=1-2h_f$ and $\Delta_{fn}=E_{fn+}+E_{fn-}$, the scalar
bubble integrands are
\begin{align}
 \mathcal B_{\sigma,f0}(z)&=
 \frac{4d_{f0}^2p^2}{E_{f0}(4E_{f0}^2-z)},\nonumber\\
 \mathcal B_{\sigma,fn}(z)&=\sum_{s=\pm1}
 \frac{4d_{fns}^2p^2}{E_{fns}(4E_{fns}^2-z)}
 +\frac{2\Delta_{fn}Y_{fn}}{\Delta_{fn}^2-z},\qquad n\geq1.
 \label{eq:sigma-explicit-bubbles}
\end{align}

In vacuum the pole
condition reduces to
\begin{equation}
 \frac{1}{2G(0)}-\frac{4N_cN_f}{\pi^2}\int_0^\infty dp\,p^2R_N^{(0)}(p)
 \frac{p^2}{E_p(4E_p^2-z_\sigma)}=0.
 \label{eq:sigma-vacuum-pole}
\end{equation}


\begin{thebibliography}{40}
\bibitem{Bali2018} G.~S. Bali, B.~B. Brandt, G. Endr{\H o}di, and B. Gl{\"a}{\ss}le, Meson masses in electromagnetic fields with Wilson fermions, \href{https://doi.org/10.1103/PhysRevD.97.034505}{Phys. Rev. D \textbf{97}, 034505 (2018)}.
\bibitem{Ding2021} H.-T. Ding, S.-T. Li, A. Tomiya, X.-D. Wang, and Y. Zhang, Chiral properties of $(2+1)$-flavor QCD in strong magnetic fields at zero temperature, \href{https://doi.org/10.1103/PhysRevD.104.014505}{Phys. Rev. D \textbf{104}, 014505 (2021)}.
\bibitem{DingZhang2026} H.-T. Ding and D. Zhang, Chiral properties of $(2+1)$-flavor QCD in magnetic fields at zero temperature, \href{https://doi.org/10.1103/qpxq-xjqc}{Phys. Rev. D \textbf{113}, 094503 (2026)}.
\bibitem{DingZhangProceedings} H.-T. Ding and D. Zhang, Pseudoscalar meson masses in magnetic fields at zero temperature from lattice QCD, \href{https://arxiv.org/abs/2611.14080}{Proceedings of xQCD 2026, arXiv:2611.14080 (2026)}.
\bibitem{Shushpanov1997} I.~A. Shushpanov and A.~V. Smilga, Quark condensate in a magnetic field, \href{https://doi.org/10.1016/S0370-2693(97)00441-3}{Phys. Lett. B \textbf{402}, 351 (1997)}.
\bibitem{Agasian2001} N.~O. Agasian and I.~A. Shushpanov, Gell-Mann--Oakes--Renner relation in a magnetic field at finite temperature, \href{https://doi.org/10.1088/1126-6708/2001/10/006}{JHEP \textbf{10} (2001) 006}.
\bibitem{Adhikari2026} P. Adhikari, Meson octet in a uniform magnetic field, \href{https://doi.org/10.1103/ldbf-16hf}{Phys. Rev. D \textbf{114}, 094003 (2026)}.
\bibitem{Avancini2017} S.~S. Avancini, R.~L.~S. Farias, M. Benghi Pinto, W.~R. Tavares, and V.~S. Tim\'{o}teo, $\pi_0$ pole mass calculation in a strong magnetic field and lattice constraints, \href{https://doi.org/10.1016/j.physletb.2017.02.002}{Phys. Lett. B \textbf{767}, 247 (2017)}.
\bibitem{GomezDumm2020} D. G{\'o}mez Dumm, M.~F. Izzo Villafa{\~n}e, and N.~N. Scoccola, Properties of magnetized neutral pions at zero and finite temperature in nonlocal chiral quark models, \href{https://doi.org/10.1103/PhysRevD.101.116018}{Phys. Rev. D \textbf{101}, 116018 (2020)}.
\bibitem{Wen2023} R. Wen, S. Yin, W.-j. Fu, and M. Huang, Functional renormalization group study of neutral and charged pions in magnetic fields in the quark-meson model, \href{https://doi.org/10.1103/PhysRevD.108.076020}{Phys. Rev. D \textbf{108}, 076020 (2023)}.
\bibitem{Coppola2019} M. Coppola, D. Gomez Dumm, S. Noguera, and N.~N. Scoccola, Neutral and charged pion properties under strong magnetic fields in the NJL model, \href{https://doi.org/10.1103/PhysRevD.100.054014}{Phys. Rev. D \textbf{100}, 054014 (2019)}.
\bibitem{Coppola2024} M. Coppola, D. Gomez Dumm, S. Noguera, and N.~N. Scoccola, Masses of magnetized pseudoscalar and vector mesons in an extended NJL model: The role of axial vector mesons, \href{https://doi.org/10.1103/PhysRevD.109.054014}{Phys. Rev. D \textbf{109}, 054014 (2024)}.
\bibitem{LiuWang2018} H. Liu, X. Wang, L. Yu, and M. Huang, Neutral and charged scalar mesons, pseudoscalar mesons, and diquarks in magnetic fields, \href{https://doi.org/10.1103/PhysRevD.97.076008}{Phys. Rev. D \textbf{97}, 076008 (2018)}.
\bibitem{Fayazbakhsh2014} Sh.~Fayazbakhsh and N.~Sadooghi, Anomalous magnetic moment of hot quarks, inverse magnetic catalysis, and reentrance of the chiral symmetry broken phase, \href{https://doi.org/10.1103/PhysRevD.90.105030}{Phys. Rev. D \textbf{90}, 105030 (2014)}.
\bibitem{Chaudhuri2019} N. Chaudhuri, S. Ghosh, S. Sarkar, and P. Roy, Effect of the anomalous magnetic moment of quarks on the phase structure and mesonic properties in the NJL model, \href{https://doi.org/10.1103/PhysRevD.99.116025}{Phys. Rev. D \textbf{99}, 116025 (2019)}.
\bibitem{Kawaguchi2023} M.~Kawaguchi and M.~Huang, Restriction on the form of the quark anomalous magnetic moment from lattice QCD results, \href{https://doi.org/10.1088/1674-1137/acc641}{Chin. Phys. C \textbf{47}, 064103 (2023)}.
\bibitem{Islam2023} C.~A. Islam, M.~S. Ali, and M. Huang, Deciding on the anomalous magnetic moment of quarks in a framework of nonlocal NJL model, \href{https://arxiv.org/abs/2302.00696}{arXiv:2302.00696 (2023)}.
\bibitem{Wen2026} R. Wen, C. Huang, and M. Huang, Functional renormalization group study of anomalous magnetic moment in a low-energy effective theory, \href{https://doi.org/10.1103/jql4-d69s}{Phys. Rev. D \textbf{113}, 054036 (2026)}.
\bibitem{Xu2021} K.~Xu, J.~Chao, and M.~Huang, Effect of the anomalous magnetic moment of quarks on magnetized QCD matter and meson spectra, \href{https://doi.org/10.1103/PhysRevD.103.076015}{Phys. Rev. D \textbf{103}, 076015 (2021)}.
\bibitem{Aguirre2021} R.~M.~Aguirre, Effects of the anomalous magnetic moments of the quarks on the neutral pion properties within a SU(2) Nambu--Jona Lasinio model, \href{https://doi.org/10.1140/epja/s10050-021-00480-1}{Eur. Phys. J. A \textbf{57}, 166 (2021)}.
\bibitem{YangFeng2025} C.-Y. Yang and S.-Q. Feng, Quark anomalous magnetic moments and neutral pseudoscalar meson dynamics with the three-flavor NJL model in magnetized quark matter, \href{https://doi.org/10.1103/mv48-r99v}{Phys. Rev. D \textbf{112}, 036008 (2025)}.
\bibitem{Lin2022} F. Lin, K. Xu, and M. Huang, Magnetism of QCD matter and the pion mass from tensor-type spin polarization and the anomalous magnetic moment of quarks, \href{https://doi.org/10.1103/PhysRevD.106.016005}{Phys. Rev. D \textbf{106}, 016005 (2022)}.
\bibitem{mother} Z. Ding, F. Lin, and X. Wang, Determining the NJL coupling and AMM in magnetized QCD matter via machine learning, \href{https://doi.org/10.1140/epjc/s10052-026-16659-z}{Eur. Phys. J. C \textbf{86}, 1362 (2026)}.
\bibitem{NJL1961} Y. Nambu and G. Jona-Lasinio, Dynamical model of elementary particles based on an analogy with superconductivity. I, \href{https://doi.org/10.1103/PhysRev.122.345}{Phys. Rev. \textbf{122}, 345 (1961)}.
\bibitem{Avancini2019} S.~S. Avancini, R.~L.~S. Farias, and W.~R. Tavares, Neutral meson properties in hot and magnetized quark matter: A new magnetic field independent regularization scheme applied to an NJL-type model, \href{https://doi.org/10.1103/PhysRevD.99.056009}{Phys. Rev. D \textbf{99}, 056009 (2019)}.
\bibitem{Munczek1995} H.~J. Munczek, Dynamical chiral symmetry breaking, Goldstone's theorem, and the consistency of the Schwinger-Dyson and Bethe-Salpeter equations, \href{https://doi.org/10.1103/PhysRevD.52.4736}{Phys. Rev. D \textbf{52}, 4736 (1995)}.
\bibitem{Fayazbakhsh2013} Sh. Fayazbakhsh and N. Sadooghi, Weak decay constant of neutral pions in a hot and magnetized quark matter, \href{https://doi.org/10.1103/PhysRevD.88.065030}{Phys. Rev. D \textbf{88}, 065030 (2013)}.
\bibitem{GMOR1968} M. Gell-Mann, R.~J. Oakes, and B. Renner, Behavior of current divergences under $\mathrm{SU}_3\times\mathrm{SU}_3$, \href{https://doi.org/10.1103/PhysRev.175.2195}{Phys. Rev. \textbf{175}, 2195 (1968)}.
\bibitem{Ferrer2014} E.~J. Ferrer, V. de la Incera, I. Portillo, and M. Quiroz, New look at the QCD ground state in a magnetic field, \href{https://doi.org/10.1103/PhysRevD.89.085034}{Phys. Rev. D \textbf{89}, 085034 (2014)}.
\bibitem{ChaoLiu2023} J. Chao and Y.-X. Liu, Dimensional reduction and the generalized pion in a magnetic field within the NJL model, \href{https://doi.org/10.1103/PhysRevD.107.074038}{Phys. Rev. D \textbf{107}, 074038 (2023)}.
\bibitem{Caprini2006} I. Caprini, G. Colangelo, and H. Leutwyler, Mass and width of the lowest resonance in QCD, \href{https://doi.org/10.1103/PhysRevLett.96.132001}{Phys. Rev. Lett. \textbf{96}, 132001 (2006)}.
\bibitem{LiWangSpectral} H. Li and Z. Wang, Multipeak structure of meson spectral functions in the presence of external magnetic fields, \href{https://doi.org/10.1103/xp69-hb8c}{Phys. Rev. D \textbf{113}, 094026 (2026)}.
\bibitem{XueYuWang2022} K. Xue, X. Yu, and X. Wang, Do we need to use regularization for the thermal part in the NJL model?, \href{https://doi.org/10.1088/1674-1137/ac2ed3}{Chin. Phys. C \textbf{46}, 013103 (2022)}.
\bibitem{Mao2019} S. Mao, Pions in magnetic field at finite temperature, \href{https://doi.org/10.1103/PhysRevD.99.056005}{Phys. Rev. D \textbf{99}, 056005 (2019)}.
\bibitem{ShengWang2021} B. Sheng, Y. Wang, X. Wang, and L. Yu, Pole and screening masses of neutral pions in a hot and magnetized medium: A comprehensive study in the Nambu--Jona-Lasinio model, \href{https://doi.org/10.1103/PhysRevD.103.094001}{Phys. Rev. D \textbf{103}, 094001 (2021)}.
\bibitem{Mei2026} J. Mei, R. Wen, M. Zhou, S. Mao, and M. Huang, Spectral function for pions in a magnetic field, \href{https://doi.org/10.1103/skmg-ql8c}{Phys. Rev. D \textbf{113}, 074031 (2026)}.
\bibitem{AvanciniMott2026} S.~S. Avancini, M. Coppola, D.~C. Duarte, R.~L.~S. Farias, N.~N. Scoccola, and W.~R. Tavares, From threshold crossing to wave-function renormalization: Defining the pion Mott temperature in a magnetic field, \href{https://arxiv.org/abs/2608.31125}{arXiv:2608.31125 (2026)}.
\bibitem{Sheng2022} B.-k. Sheng, X. Wang, and L. Yu, Impacts of inverse magnetic catalysis on screening masses of neutral pions and sigma mesons in hot and magnetized quark matter, \href{https://doi.org/10.1103/PhysRevD.105.034003}{Phys. Rev. D \textbf{105}, 034003 (2022)}.
\bibitem{DingScreen2025} H.-T. Ding, J.-B. Gu, S.-T. Li, and R. Thakkar, Chiral condensates and screening masses of neutral pseudoscalar mesons from lattice QCD at physical quark masses, \href{https://doi.org/10.1103/PhysRevD.111.074513}{Phys. Rev. D \textbf{111}, 074513 (2025)}.
\bibitem{ShengEtAl2026preprint} B.-K. Sheng, Z. Ding, D. Li, X. Wang, and L. Yu, Exploring $U_A(1)$ symmetry restoration in a magnetic field by meson screening masses in the NJL model, \href{https://arxiv.org/abs/2609.35468}{arXiv:2609.35468 (2026)}.
\end{thebibliography}
\end{document}